\documentclass[]{elsarticle}
\usepackage{amsmath}
\usepackage{multirow}
\usepackage{booktabs}
\usepackage{multirow}
\usepackage{array}
\usepackage{geometry}

\usepackage{epstopdf} 
\usepackage{color}
\usepackage{lscape}
\biboptions{sort&compress}
\journal{Intermetallics}
\usepackage{graphicx}
\usepackage{makecell}
\begin{document}

\begin{frontmatter}
\title{A new approach for the determination of the activation parameters of structural relaxation of metallic glasses}

\author[mymainaddress3]{J.B. Cui}  
\author[mymainaddress]{S.L. Scherbakov}
\author[mymainaddress]{E.V. Goncharova}
\author[mymainaddress]{A.S. Makarov}
\author[mymainaddress3]{G.J. Lyu}
\author[mymainaddress3]{J.C. Qiao}
\author[mymainaddress4]{N.P. Kobelev}
\author[mymainaddress]{V.A. Khonik}
\corref{mycorrespondingauthor}
\ead{v.a.khonik@yandex.ru}
\address[mymainaddress]{Department of General Physics, State Pedagogical University, Lenin Street 86, Voronezh 394043, Russia}
\address[mymainaddress3]{School of Mechanics and Transportation Engineering, Northwestern Polytechnical University, Xi'an 710072, China}
\address[mymainaddress4]{Institute of Solid State Physics, Russian Academy of Sciences, Chernogolovka, Moscow district 142432, Russia}

\begin{abstract}

A new method is proposed for estimating the relaxation time of metallic glasses from isothermal measurements of shear viscosity and shear modulus, explicitly accounting for the activation entropy $\Delta S$. Estimates of $\Delta S$ obtained from experiments specifically designed for this purpose show that including this entropic contribution substantially reduces the activation Gibbs free energy. Consequently, incorporating $\Delta S$ is essential for a rigorous analysis of the relaxation kinetics in metallic glasses.
\end{abstract}


\end{frontmatter}

\section{Introduction}

The concept of activation parameters originates from the transition state theory suggested long ago \cite{Eyring1935,CagleJAP1951} and has become an indispensable tool in materials science for understanding and predicting the kinetics of various processes. These parameters provide a fundamental link between atomic-scale mechanisms and macroscopic material behavior, enabling researchers to predict material stability and service lifetime under various conditions, design materials with tailored kinetic properties, and develop accurate constitutive models for engineering applications. The relaxation time  $\tau$
for different relaxation kinetic processes in this case is described by the Arrhenius equation,

\begin{equation}
\tau=\tau_0\;\exp\left(\frac{\Delta \Phi}{k_BT}\right)=\tau_0\;\exp\left(\frac{\Delta H-T\Delta S}{k_BT}\right)=f_{0}^{-1}\exp\left(\frac{-\Delta S}{k_B}\right)\;\exp\left(\frac{\Delta H}{k_BT}\right)={f_0^*}^{-1}\exp\left(\frac{\Delta H}{k_BT}\right)={\tau_0^*}\exp\left(\frac{\Delta H}{k_BT}\right), \label{tau}
\end{equation}
where the term $k_BT$ has its usual meaning and the "activation parameters" are:  $\Delta \Phi$ is the activation Gibbs free  energy, $\Delta H$  the activation enthalpy, $\Delta S$  the activation entropy, $\tau_0^*=(f_0^{*})^{-1}$ is a pre-exponential multiplier and $f_0^{*}$ is the apparent attempt frequency. The activation entropy $\Delta S$ decreases the height of the energy barrier $\Delta \Phi$ and thus decreases the relaxation time $\tau$ because of an increase of the apparent attempt frequency as

\begin{equation}
f_{0}^{*}=f_{0}\;\exp(\Delta S/k_B),  \label{f_eff}
\end{equation}
where $f_0$ is the true attempt frequency usually assumed equal to the characteristic frequency of atomic vibrations. Equation (\ref{tau}) together with formula (\ref{f_eff}) written either for the relaxation time or for other quantities (e.g. for the defect concentration) with/without certain simplifications are widely used for a description of different processes in crystalline materials \cite{Gottstein2004}.  

The same approach is extensively applied in the case of metallic glasses (MGs) for the analysis of different atomic-scale processes, such as atomic diffusion, shear transformation zone operation, viscous flow, anelastic relaxations, \textit{ etc} \cite{QiaoProgMaterSci2019,WangMaterFutures2025}. In particular, it is often applied for the study of MGs' structural relaxation, which originates from the non-crystalline nature of glass \cite{HaruyamaJNCS2002,FanActaMater2004,HuLPhysChem2009,ChengProgMaterSci2011,EvensonActaMater2011,MeiJNCS2011}. 
However, this approach has certain limitations. First, by  definition, it cannot be applied when the structure changes significantly upon temperature scanning merely because of changes of the activation enthalpy $\Delta H$ and/or activation entropy $\Delta S$ that make the relaxation time temperature dependent. It is to be emphasized that the activation entropy constitutes  an important general  parameter to characterize the relaxation in various glassy systems regardless of the chemical bonding and packing nature.

Second, naturally, this approach cannot be used for isothermal tests although one often requires knowledge of the underlying activation parameters. In this case, one can derive the activation enthalpy by applying the Activation Energy Spectrum (AES) model. This model was derived long ago \cite{Primak1955} for the case of distributed activation enthalpies \cite{Primak1955} and later applied to the analysis of distributed relaxations in MGs \cite{GibbsJMaterSci1983,KhonikPhysStatSol2000}. In particular, it was shown within the framework of this approach that at a particular  time instant $t$ at a temperature $T$ the relaxation is governed mainly by a single enthalpy $H_0(T,t)$ called the characteristic enthalpy. For isothermal conditions, the characteristic enthalpy logarithmically increases with time as \cite{GibbsJMaterSci1983,KhonikPhysStatSol2000}

\begin{equation}
  \Delta H_0=k_BT\;\ln(f_{0}^{*}t), \label{H_0}
  \end{equation}
  
This equation is used to recover the AES under certain assumptions \cite{KhonikJNCS1994}. However, the AES model does not give any way to determine  $f_0^*$ and usually this quantity is simply accepted to be of the order of the Debye frequency ($\approx 10^{13}$ s$^{-1}$). The validity of this claim is generally unclear. 

In this work, we suggest a new method for the calculation of the activation enthalpy of MGs in the case of a constant temperature using experimental data on the shear viscosity and shear modulus relaxation. The method gives an explicit expression for the apparent attempt frequency and also shows the effect of the activation entropy on the relaxation time.

\section{Calculation of the activation parameters}

Isothermal shear viscosity can be derived from tensile creep measurements as \cite{TaubScrMet1979}

\begin{equation}
\eta=\frac{\sigma}{3\;\dot{\varepsilon}} , \label{eta}
\end{equation}
where $\sigma$ is the applied tensile stress, which results in the tensile strain rate $\dot{\varepsilon}$. Consider long times $t\gg t_0$, where $t_0$ is the preannealing time before the beginning of creep.  It has been reliably documented that in this case the shear viscosity $\eta$ of as-cast MGs linearly increases with time \cite{KhonikPhysStatSol2000,TaubActaMet1980,KhonikActaMater1998}, i.e.
\begin{equation}
\eta (t) = Bt+\eta_0, \label{eta_linear}
\end{equation}
where $B=\partial \eta/\partial t$ and $\eta_0$ are some constants. On the other hand, the unrelaxed (high-frequency) shear modulus $G$ of as-cast MGs at a constant temperature increases with time as \cite{KhonikPRL2008}

\begin{equation}
g(t)=\frac{G(t)}{G_0}-1=C\;\ln\left(1+\frac{t}{\theta}\right),  \label{g}
\end{equation}
where the measurement time is counted from $t = 0$, $G_0 = G(t = 0)$, and $\theta$ is a constant. The dimensionless quantity $C$ is time-independent but depends on temperature, i.e. $C(T) = \partial g / \partial (\ln t) \neq f(t)$ at $t\gg \theta$.

Using Eq.(\ref{g}) at long times $t\gg \tau$, one arrives at 
\begin{equation}
G(t)=G_0\left[g(t)+1\right]=G_0\left[C\;\ln\left(\frac{t}{\theta}\right)+1\right]. \label{G}
\end{equation}

At temperatures $T<T_g$ ($T_g$ is the glass transition temperature), the rheological behavior of MGs is mainly viscoelastic and follows the Maxwell model \cite{KhonikJNCS2001}. This in turn means that the corresponding relaxation time
\begin{equation}
\tau=\frac{\eta}{G} \label{Maxwell_tau}
\end{equation}
should obey the Arrhenius law (\ref{tau}). Then, using Eqs. (\ref{tau}), (\ref{eta_linear}) and (\ref{Maxwell_tau}) one can assume that

\begin{equation}
\tau_0\;\exp \left(\frac{\Delta \Phi}{k_BT}\right)=\frac{Bt+\eta_0}{G_0\left[C\;\ln \left(t/\theta\right)+1\right]}
\end{equation}
Then, taking into account that even at long times ($t\gg\eta_0/B$) 
the quantity $C\ln\left(t/\theta\right)$ is much less than unity and using Eq.(\ref{tau}), one can arrive at the activation enthalpy
\begin{equation}
\Delta H=k_BT\; \ln\left[\frac{Bf_0 \;\exp\left( \frac{\Delta S}{k_B}\right)}{G_0}t\right], \label{Delta_H}
\end{equation}
where $f_0$ is the true attempt frequency as defined above. It is seen that Eq.(\ref{Delta_H}) is equivalent to the characteristic activation enthalpy derived in the AES model given by Eq.(\ref{H_0}) with the apparent attempt frequency 

\begin{equation}
f_0^{app}= G_0^{-1}Bf_0 \;\exp\left( \frac{\Delta S}{k_B}\right). \label{nu_app}
\end{equation}
It follows that $f_0^{app}$ is different from $f_0^*$ in Eq.(\ref{f_eff}).

Thus, Eqs. (\ref{Delta_H}) and (\ref{nu_app}) provide a new independent explicit estimate of the activation enthalpy $\Delta H$ and apparent attempt frequency $f_0^{app}$. It is seen that $f_0^{app}$ is affected by \textit{i}) the shear modulus $G_0$, \textit{ii}) the time derivative of the shear viscosity $B$ defined by Eq.(\ref{eta_linear}) and \textit{iii}) the activation entropy $\Delta S$.

Equation (\ref{Delta_H}) can be rewritten in the form   

\begin{equation}
\Delta H=k_BT\left[\ln\left( \frac{Bf_0}{G_0}t\right)+\frac{\Delta S}{k_B}\right]. \label{DeltaH_2}
\end{equation}
On the other hand, the AES model yields an expression for the characteristic activation enthalpy $\Delta H_0$ under linear heating conditions derived from the numerical solution of a relaxation equation \cite{KhonikJAP2000}:
\begin{equation}
  \Delta H_0 = A \times T, \label{DeltaH_0}
\end{equation}
where $A \approx 3.17 \times 10^{-3}$ eV/K with a weak dependence on the heating rate and the choice of the attempt frequency. 

Now consider that a sample is \textit{instantaneously} heated to a temperature $T$, pre-annealed for time $t_0$ at this temperature, and creep measurement is initiated thereafter. At the very beginning of the measurement, the characteristic enthalpy given by Eq.~(\ref{DeltaH_0}) should coincide with the activation enthalpy (\ref{DeltaH_2}) with $t = t_0$, i.e.,

\begin{equation}
A\times T=k_BT\left[\ln\left( \frac{Bf_0}{G_0}t_0\right)+\frac{\Delta S}{k_B}\right]. \label{Equality}
\end{equation}

This equation gives the activation entropy of interest:
  \begin{equation}
  \frac{\Delta S}{k_B}=\frac{A}{k_B}-\ln\left( \frac{Bf_0}{G_0}t_0\right). \label{DeltaS_fin}
  \end{equation}
Provided that the true attempt frequency $f_0$ and effective preannealing time $t_0$ are known, this relationship can be used to calculate $\Delta S$ using experimental data on isothermal shear viscosity and shear modulus relaxation.

 \section{Experimental}
   
Glassy Pd$_{40}$Cu$_{30}$Ni$_{10}$P$_{20}$, Zr$_{56}$Co$_{28}$Al$_{16}$, Zr$_{50}$Cu$_{34}$Ag$_{8}$Al$_{8}$, Cu$_{49}$Hf$_{42}$Al$_{9}$ and  high-entropy  La$_{20}$Ce$_{20}$Y$_{20}$Ni$_{20}$Al$_{20}$ (at.\%) prepared in both ribbon (30 $\mu$m thick) and bulk (2 mm thick) forms were tested. The amorphous nature of the glasses was verified by X-ray diffraction. Glass transition temperatures $T_g$ were derived from differential scanning calorimetry  scans (Hitachi DSC 7020 calorimeter operating in a flowing high-purity N$_2$ atmosphere) as the onset of the endothermal heat flow at a heating rate of 3 K/min. Creep tests were performed on ribbon samples using a dynamic mechanical analyzer (DMA) TA 850 in stress control mode operating in a flowing N$_2$ atmosphere. The samples were heated to the testing temperatures, which were chosen as $0.80\;T_g$, $0.83\;T_g$, $0.86\;T_g$, and $0.89\;T_g$, annealed for 10 min at these temperatures, loaded with a stress of $\sigma = 100 \pm 5$ MPa, and the creep strain was then measured for approximately 9 hours.

The shear viscosity was then calculated according to Eq.~(\ref{eta}). Each creep test was performed on a new sample. The room-temperature high-frequency shear modulus was measured by resonant ultrasound spectroscopy (RUS) on bulk samples using a setup similar to that described in Ref.~\cite{BalakirevRevSciInstrum2019}. The high-frequency shear modulus  (500--600 kHz) at elevated temperatures was measured by the electromagnetic acoustic transformation (EMAT) method as described in Ref.~\cite{KonchakovJNCS2023}. In this case, a sample was heated to the testing temperature and shear modulus measurements were initiated right after that. A new sample was used for measurements at each temperature.

\section{Results}

\begin{figure}[t]
\begin{center}
\includegraphics[scale=0.8]{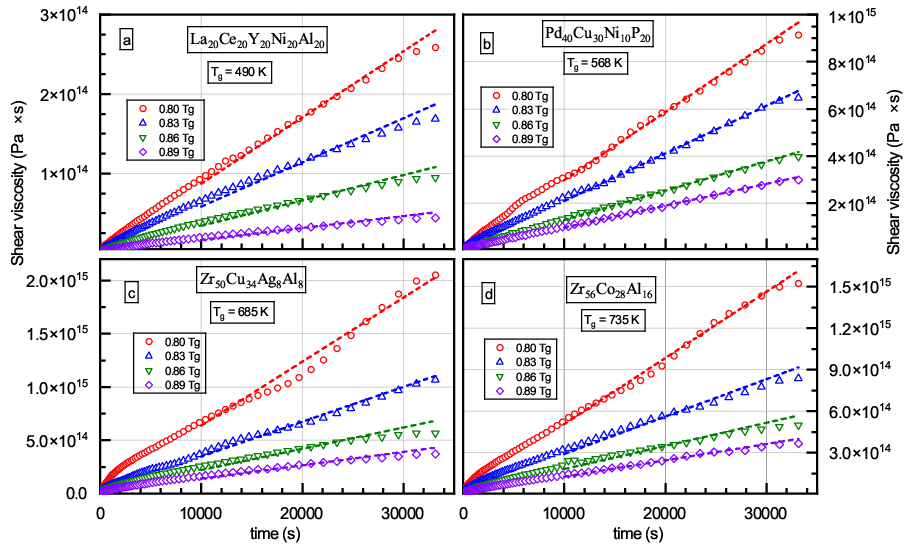}
\caption[*]{\label{Fig1.eps} Time dependences of the shear viscosity $\eta$ of MGs under investigation at indicated temperatures.  Pearson's $R$-values confirming linear time behavior are not worse than 0.97.}
\end{center}
\end{figure}

\begin{table}[t]
\caption{\label{tab:table1} Glasses under investigation, their glass transition temperatures $T_g$, shear moduli at room temperature $G_0$, testing temperatures $T$, derivatives of the shear viscosity over time $B=\partial \eta/\partial t$ (see Eq.(\ref{eta_linear})), ratios $B/G_0$ and activation entropies $\Delta S/k_B$ calculated with Eq.(\ref{DeltaS_fin}) assuming the preannealing time $t_0=100$ s and true attempt frequency $f_0=1\times 10^{12}$ Hz.  } 

\centering
\begin{tabular}{c c c c c}
\toprule
Glass & Temperature (K) & $B$ (GPa)  & $B/G_0$ &$\Delta S/k_B$  \\
 &  & $\pm 0.1$ GPa &    & \\
\midrule
Pd$_{40}$Cu$_{40}$Ni$_{10}$P$_{20}$ & 0.80 Tg & 28.9 & 0.90  & 2.8\\
Tg=568 K & 0.83 Tg & 20.2 & 0.63  & 3.1 \\
$G_0 \approx 32$ GPa & 0.86 Tg & 12.4 & 0.38 &  3.6 \\
$f_0^*=3\times 10^{18}$ s$^{-1}$ & 0.89 Tg & 9.3 & 0.29  & 3.9\\
\midrule
Zr$_{56}$Co$_{28}$Al$_{16}$ & 0.80 Tg & 47.8 & 1.40 &  2.3 \\
Tg=735 K & 0.83 Tg & 27.0 & 0.79  & 2.9 \\
$G_0\approx 34$ GPa& 0.86 Tg & 16.9 & 0.50  & 3.4\\
& 0.89 Tg & 9.3 & 0.27 &  4.0 \\
\midrule
Zr$_{50}$Cu$_{40}$Ag$_{4}$Al$_{6}$ & 0.80 Tg & 60.1 & 1.72 & 2.1 \\
Tg=685 K & 0.83 Tg & 32.7 & 1.02 & 2.7\\
$G_0 \approx 35$ GPa & 0.86 Tg & 20.0 & 0.62  & 3.2 \\
& 0.89 Tg & 12.6 & 0.39  & 3.6 \\
\midrule
La$_{20}$Ce$_{20}$Y$_{20}$Ni$_{20}$Al$_{20}$ & 0.80 Tg & 8.3 & 0.49 &  3.4 \\
Tg=490 K & 0.83 Tg & 5.6 & 0.33 &  3.8 \\
$G_0 \approx 17$ GPa & 0.86 Tg & 3.2 & 0.19 & 4.3 \\
& 0.89 Tg & 1.5 & 0.09 &  5.1 \\
\midrule
Cu$_{49}$Hf$_{42}$Al$_{9}$ & 0.80 Tg & 52.4 & 1.31 &  2.4 \\
Tg=765 K & 0.83 Tg & 38.1 & 0.95 &  2.7 \\
$G_0 \approx 40$ GPa & 0.86 Tg & 18.6 & 0.46 & 3.5 \\
& 0.89 Tg & 10.2 & 0.26 &  4.0 \\
\bottomrule
\end{tabular}
\end{table}

Figure \ref{Fig1.eps} shows the time dependence of the shear viscosity $\eta$ at all testing temperatures for every glass. The pattern for all MGs and all testing temperatures is essentially the same: $\eta$ increases linearly with time, as documented long ago and assumed above in Eq.~(\ref{eta_linear}). According to Eqs.~(\ref{Delta_H}) and (\ref{nu_app}), further analysis requires the derivatives $B = \partial \eta / \partial t$ for each glass and each temperature. These quantities, along with the room-temperature shear moduli $G_0$, are listed in Table 1.

\begin{figure}[t]
\begin{center}
\includegraphics[scale=0.8]{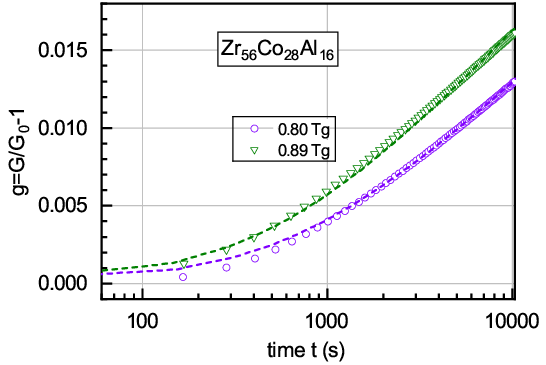}
\caption[*]{\label{Fig2.eps} Time dependences of the normalized shear modulus change $g$ for glassy   Zr$_{56}$Co$_{28}$Al$_{16}$ at indicated temperatures. Fitting by the approximation function given by Eq.(\ref{g}) (dashed curves) is indicated.  }
\end{center}
\end{figure}

Figure \ref{Fig2.eps} gives, as an example, time dependences of the relative change of the shear modulus $g(t)=G(t)/G_0-1$ for glassy Zr$_{56}$Co$_{28}$Al$_{16}$ at the lowest and highest testing temperatures. The dashed curves provide fitting according to Eq.(\ref{g}). It is seen that $g(t)$ increases linearly with the logarithm of time at $t>900$--$1000$ s, in line with this equation, as assumed above (see Eq.(\ref{Delta_H})). Similar results were obtained for other testing temperatures and MGs under investigation as well as in earlier experiments \cite{KhonikPRL2008}. However, since $g(t)$-kinetics does not enter the final expression for the activation entropy (\ref{DeltaS_fin}), this kinetics is insignificant for the present analysis and that is why all corresponding results are not shown here.

It is also to be noted that Eq.(\ref{DeltaS_fin}) assumes that the shear modulus $G_0$ corresponds to the testing temperature. Meanwhile, the shear modulus of MGs decreases by about 10\% upon heating to the glass transition temperature. Due to the logarithmic dependence on $G_0$, this change is unimportant and we take the room-temperature value of $G_0$ for the entropy estimates.

\section{Discussion}
   
As argued above, the activation entropy $\Delta S/k_B$ is an important quantity for the calculation of the relaxation time. According to Eq.(\ref{DeltaS_fin}), this quantity is dependent on the effective preannealing time $t_0$ and the ratio 
$B/G_0$, which is listed in Table 1. To estimate $t_0$, we take into account, first, the preannealing time of 600 s before creep onset (see Experimental section above) and, second, some transient period upon transition from linear heating to isothermal condition, which is about 30-40 s. Combining these times, we accept the effective preannealing time $t_0=630$ s.

Besides that, Eq.(\ref{DeltaS_fin}) for the activation entropy contains the true attempt frequency $f_0$. Typically, estimates of the relaxation time assume that this frequency $f_0$ is of the order of the Debye frequency and that is why it is taken to be $10^{13}$ s$^{-1}$--$10^{14}$ s$^{-1}$.
However, the viscosity and shear modulus relaxations considered here are believed to be caused not by "regular" atoms of glass but by its structural defects. Therefore, the attempt frequency should be taken as the vibrational frequency of atoms belonging to these defects. Although defects in glasses cannot yet be unambiguously identified, the prevailing viewpoint is that they are associated with the low-temperature (boson) peak in the vibration density of states (VDoS) determined by heat capacity or inelastic neutron scattering measurements. It is believed that the boson peak is characteristic of all non-crystalline materials \cite{AngellJPCM2000,LiNatCommun2026} while its nature is related to the excess (compared to the Debye level) vibrational density of states in the low-frequency region (in the range $(0.25 -  2.5)\times 10^{12}$ Hz that corresponds to the energies of $1 - 10$ meV) \cite{GuerdanePRL2008,JaksePRB2012,LiNatCommun2026}.

It was suggested long ago that the boson peak arises from low-frequency resonant vibrations of atoms in defects whose properties are similar to interstitial dumbbells \cite{GranatoPhysica1996}. This theoretical framework was later confirmed by the experiments establishing a relationship between the boson peak in the heat capacity  and the shear modulus relaxation while the latter reflects changes in the concentration of interstitial-dumbbell-type defects (essentially elastic dipoles) in MGs \cite{VasilievPRB2009,KhonikPSSRRL2018}. Besides that the boson peak is related to the relaxation enthalpy associated with these changes \cite{KhonikPSSRRL2018,MitrofanovPSSRRL2019}.

Compelling evidence linking the boson peak to interstitial dumbbells was also presented in a fundamental work by Brink \textit{et al.} \cite{BrinkPRB2016}. The authors studied the high-entropy equiatomic alloy CuNiFeCo and showed that introducing interstitial dumbbells into the crystal gives rise to a boson peak in the frequency range $(0.5 - 1)\times 10^{12}$ Hz, and the height of this peak increases with defect concentration. The same alloy in the \textit{glassy} state also exhibits a boson peak 
near $1\times 10^{12}$ Hz that is entirely analogous to that in the crystal. Similar results were obtained for copper in both crystalline and amorphous states. In glassy Cu, the boson peak is located at a smaller frequency of about $0.5 \times 10^{12}$ Hz.

Thus, we believe that structural relaxation in MGs is governed by the evolution of the system of defects similar to dumbbell interstitials (elastic dipoles), and this approach provides quite a few quantitative explanations of different relaxation phenomena in MGs, as reviewed recently \cite{KobelevUFN2023}. In this case, the relaxation process in glass is related to atomic movements in interstitial-type elastic dipoles. Then, it is natural to accept the characteristic vibration frequency of these defects as the attempt frequency. Accepting the aforementioned results by Brink \textit{et al.} \cite{BrinkPRB2016} for the glassy state, the true vibration frequency \(f_0 = 1\times 10^{12}\) Hz seems to be a reasonable choice.

The values of the activation entropy obtained with this quantity $f_0$ using Eq.(\ref{DeltaS_fin}) are listed in the Table for all glasses studied and all testing temperatures. It is seen that the $\Delta S/k_B$ values are quite significant, ranging from 2.1 to 5.1. These values generally agree with the activation entropy of defect reorientation $\Delta S_r$ in different MGs determined by internal friction measurements to be in the range $4\leq \Delta S_r/k_B\leq 15$ \cite{AfoninJALCOM2024}. On the other hand, the entropy $\Delta S_d$ per defect for different MGs was found to be $(18 - 32)k_B$ and it is this entropy that is related to the low-frequency modes in the vibrational spectra of the atoms belonging to the defect \cite{MakarovJPCM2021}. Although the activation entropy $\Delta S$ in the present investigation is not the same as the entropy per defect $\Delta S_d$ and the entropy of defect reorientation $\Delta S_r$, the large values of these quantities have to be outlined.

We also note a clear trend for increasing the activation entropy by about $39 \% - 74\%$ with growing testing temperature from $0.80\;T_g$ to $0.89\;T_g$ for all MGs under study (see the Table 1). This indicates a significantly enhanced role of structural disorder in the relaxation kinetics upon approaching the glass transition. Besides that, it is important to notice that the activation entropy is dependent on the choice of the effective preannealing time $t_0$ (see Eq.(\ref{DeltaS_fin})). Meanwhile, the latter can be varied within wide limits leading to a significant change of the activation entropy. For instance, a decrease of $t_0$ to 60 s instead of 630 s as accepted above, leads to a large increase of the activation entropy to the range $4.5 \leq \Delta S/k_B \leq 7.4$. This means that the entropy effect is most significant at short times but decreases with ongoing structural relaxation. In other words, the degree of structural order increases due to structural relaxation. It is then natural to expect a corresponding decrease of atomic mobility, which is quantified by increasing shear viscosity. It is this viscosity behavior that is indeed observed (see Fig.\ref{Fig1.eps}). It is also worthy of notice that this behavior is hardly to detect by direct diffraction studies but, as we show here, it can be easily determined by entropy calculations. To our knowledge, the above facts on the role of the activation entropy in MGs' relaxation behavior are mentioned for the first time in the literature.

The activation entropy $\Delta S$ listed in the Table 1 leads to a substantial change in the estimates of the relaxation time. Indeed, denoting the relaxation time at zero activation entropy as $\tau_H$ and the relaxation time accounting for the activation entropy as $\tau_S$ and using Eq.(\ref{tau}) one obtains that $\tau_H/\tau_S=\exp(\Delta S/k_B)$. Then, taking the $\Delta S/k_B$ values from the Table 1, one obtains the ratio $\tau_H/\tau_S$ ranging from 8 to 164. For a preannealing time by ten times smaller, $t_0=60 $, this ratio becomes much bigger, $90\leq \tau_H/\tau_S \leq 1630$.

Thus, one has to conclude that the activation entropy significantly reduces the activation Gibbs free energy $\Delta \Phi$ and decreases the relaxation time $\tau$ by one to two orders of magnitude depending on the preannealing time $t_0$, viscosity growth rate $B$ and shear modulus $G$. Although the above estimates of the activation entropy $\Delta S$ significantly strongly rely on the choice of the true attempt frequency $f_0$ and that is why are rather  crude,  they clearly show that $\Delta S$ must be a necessary component of a correct analysis of MGs' relaxation kinetics.

\section{Conclusions}

We propose  a novel method for determining the relaxation time of MGs that accounts for the activation entropy $\Delta S$ based on isothermal shear viscosity and shear modulus data. Creep and shear modulus measurements conducted on five MGs across a range of temperatures enabled the estimation of the activation enthalpy $\Delta H$ and activation entropy $\Delta S$. Although the latter is typically neglected in the literature, our findings reveal that it is quite significant, with values ranging from 2.1 to 5.1 in units of $k_B$ for the different glass compositions and increasing systematically as the glass transition temperature is approached. These $\Delta S/k_B$-values are generally consistent with the large values of the entropy per defect in MGs and the entropy associated with defect reorientation under alternating mechanical stress, as reported in previous studies.

Large values of the activation entropy $\Delta S$ substantially reduce the activation Gibbs free energy $\Delta \Phi$, thereby decreasing the estimated relaxation time by one to two orders of magnitude, depending on glass composition and experimental conditions. Although the obtained estimates of $\Delta S$ are rather approximate, they nonetheless indicate that the activation entropy constitutes a major parameter governing the relaxation behavior and is essential for a rigorous analysis of the kinetics of relaxation phenomena in MGs.

\section{Acknowledgements}
The authors are grateful to Prof. T. Wada and Prof. H. Kato for support of this research,  Institute for Materials Research, Tohoku University, Sendai 980-8577, Japan.

\end{document}